\documentclass{JUSTC}

\usepackage{algorithm,algorithmicx,algpseudocode}%

\usepackage{rotating}
\usepackage{booktabs}
\usepackage{hyperref}
\usepackage{cleveref}
\usepackage{graphicx}
\usepackage{natbib}
\usepackage{lineno,hyperref}
\usepackage{amssymb}
\usepackage{lineno}
\usepackage{rotating}
\usepackage{lipsum} 
\usepackage{academicons}
\usepackage{amsmath}
\usepackage{siunitx}

\type{Manuscript type}
\title{Connection Between Star-Formation Rate and Eddington Ratio in Different Spectral and Morphological Galaxy Types}

\author[1,2,\Letter]{Huynh Anh N. Le}
\author[1,2,\Letter]{Yongquan Xue}
\author[3,\Letter]{Xiaozhi Lin}

\email{lha@ustc.edu.cn}
\email{xuey@ustc.edu.cn}
\email{linxiaozhi@axhu.edu.cn}

\runningtitle{Star Formation Rate versus Eddington Ratio}
\runningauthor{Le, Xue, \& Lin}

\address{Department of Astronomy, University of Science and Technology of
China, Hefei 230026, China}

\address{School of Astronomy and Space Science, University of Science and Technology of China, Hefei 230026, China}

\address{School of Electronic Engineering and Intelligent Manufacturing, Anhui Xinhua University, Hefei 230088, China}

\def\gsim{\mathrel{\rlap{\lower4pt\hbox{\hskip1pt$\sim$}}
    \raise1pt\hbox{$>$}}}         

\def\lsim{\mathrel{\rlap{\lower4pt\hbox{\hskip1pt$\sim$}}
    \raise1pt\hbox{$<$}}}         

\GraphicalAbstract[]{%
    \vspace{15pt}%
    \makebox[\textwidth][c]{%
        \includegraphics[width=0.75\textwidth]{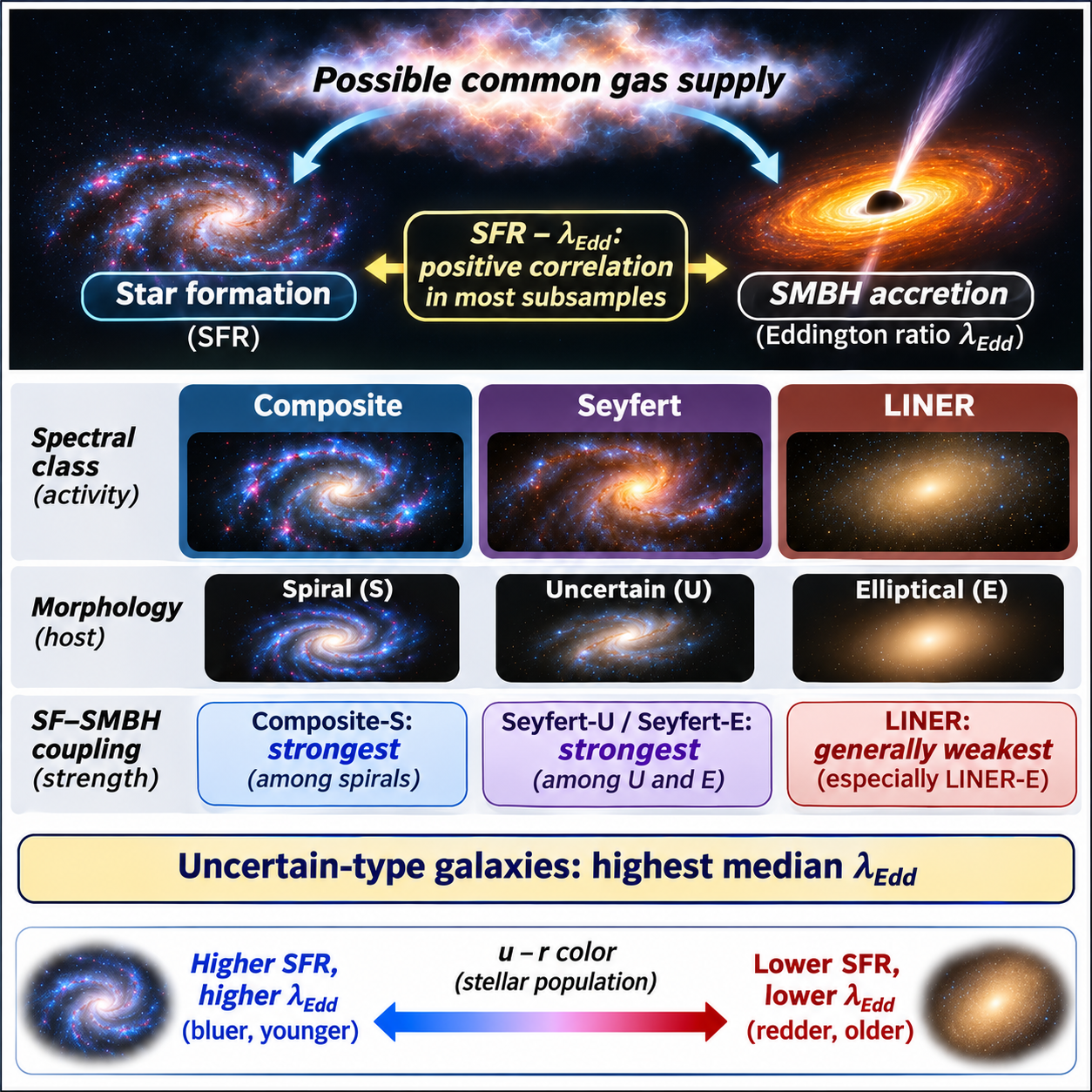}%
    }%
}
\abstract{
We investigate the connection between star formation and supermassive black hole (SMBH) accretion using a large sample of galaxies at $\rm z < 0.3$ with high-quality spectra from the Sloan Digital Sky Survey. The galaxies are classified into composite, Seyfert, and Low-Ionization Nuclear Emission-Line Region (LINER) spectral classes and further separated into spiral (S), uncertain-type (U), and elliptical (E) morphological types. We examine the relation between star-formation rate (SFR) and Eddington ratio, together with extinction-corrected UV-to-optical color ($\rm u - r$), and test its dependence on host morphology. We find positive correlations between SFR and Eddington ratio in most spectral and morphological subsamples, with high-SFR, high-Eddington-ratio systems generally associated with young stellar populations (i.e., having bluer colors). Additionally, the median Eddington ratio is highest in uncertain-type galaxies compared to spiral and elliptical types. The strength of the correlation depends strongly on both spectral class and morphology. Among spiral galaxies, composite-S systems show the strongest correlation. In contrast, among uncertain-type and elliptical galaxies, Seyfert-U and Seyfert-E systems exhibit the strongest correlations, respectively. LINER galaxies generally show the weakest correlations, particularly LINER-E systems. These results suggest that star formation and radiative SMBH accretion are linked through a common gas supply, while the weak coupling in elliptical galaxies may indicate a reduced cold-gas supply in massive, quiescent galaxies.
}


\begin{document}

\maketitle 

\section{Introduction}\label{sec:intro}

Gas supply plays a crucial role in the evolutionary process of galaxies and active galactic nuclei (AGNs). Star formation and supermassive black hole (SMBH) accretion may be fueled by the same common gas reservoir. In gas-rich galaxies, cold gas can simultaneously sustain star formation on galactic scales and fuel accretion onto the central SMBH, thereby linking star-formation rate (SFR) to AGN activity \citep[e.g.,][]{Kauffmann09,Hickox+14,Heckman+14}. However, these two processes operate on very different spatial scales: star formation occurs throughout the host galaxy in the interstellar medium (ISM), whereas SMBH accretion occurs in the central nuclear region. Their observed relationship may therefore be affected by many factors of AGN and host-galaxy properties. The connection between star formation and SMBH accretion may vary among different galaxy populations.

Host-galaxy morphology may provide an important clue to this connection. Late-type (spiral) galaxies generally contain larger cold-gas reservoirs and exhibit more active star formation, whereas early-type (elliptical) galaxies are typically more massive, gas-poor, and dominated by older stellar populations. In massive quiescent galaxies, SMBH fueling may become less directly connected to star formation and may instead be sustained partly by gas returned through stellar mass loss or by the surrounding hot gaseous atmosphere \citep[e.g.,][]{Ciotti07,Pellegrini12,Ho08}. Such differences in gas supply may lead to different relationships between SFR and Eddington ratio among spiral, elliptical, and morphologically uncertain-type systems.

Previous studies have investigated the connection between star formation and AGN activity, as well as the dependence of AGN accretion on host-galaxy properties \citep[e.g.,][]{Kewley+06, Schawinski+07, Kauffmann09, Hickox+14}. However, relatively few studies have simultaneously examined how the SFR--Eddington ratio relation varies with both optical emission-line class and host morphology while also controlling for stellar mass. This kind of study, using a large sample and high-quality survey data, is necessary for deepening our understanding of the correlation between SFR and AGN activity, as well as the evolution of galaxies and AGNs.

In our previous studies \citep{Le+25a,Le+25b}, by using a sample ($\sim$113,000 galaxies; $\rm z < 0.3$) with high-signal-to-noise (S/N) emission-line and continuum spectra, we investigated the connections among star formation, SMBH accretion, and other host-galaxy properties. In this work, we focus specifically on the SFR--Eddington ratio relation and investigate how this connection depends on spectral class, host morphology, and stellar mass. We separate the galaxies into composite, Seyfert, and Low-Ionization Nuclear Emission-Line Region (LINER) classes and further classify them as spiral, uncertain-type, or elliptical galaxies. By examining the SFR--Eddington ratio relation in different stellar-mass bins and using the UV-to-optical color ($\rm u - r$) as an indicator of stellar population properties, we aim to interpret in detail the connection between star formation and SMBH accretion. 

In Section \ref{section:sample}, we describe the sample selection process. Section \ref{section:analysis} provides brief information on the measurement and analysis of source physical properties. Section \ref{section:result} presents the results and discussions. The summary is provided in Section \ref{section:sum}. The following cosmological parameters are used throughout the paper: $H_0 = 70$~km~s$^{-1}$~Mpc$^{-1}$, $\Omega_{\rm m} = 0.30$, and $\Omega_{\Lambda} = 0.70$.

\section{Sample Selection}\label{section:sample}

We began with a parent set of 235{,}922 emission–line nearby galaxies ($z < 0.3$) drawn from the MPA--JHU value–added catalog \citep{Brinchmann+04}, constructed from Sloan Digital Sky Survey (SDSS) DR7 \citep{Abazajian+09}. Objects were required to have a continuum S/N of at least 10, and S/N $\ge 3$ in each of the following lines: $\rm H\beta$, [O\,III] $\lambda5007$, $\rm H\alpha$, and [N\,II] $\lambda6583$. We then limited the sample to systems with strong emission features, defined by a peak–to–noise ratio $>5$ for H$\alpha$ and [O\,III], which yielded 112{,}726 galaxies. Using the Baldwin--Phillips--Terlevich (BPT) diagnostic \citep{Baldwin+81}, these were divided into star–forming (69{,}262), composite (20{,}712), Seyfert (14{,}067), and LINER (8{,}685) galaxies. Cross–matching with Galaxy Zoo\footnote{\url{https://data.galaxyzoo.org/}} \citep{Lintott+11} provided morphological labels that we group as elliptical (E: early-type), spiral (S: late-type), and uncertain-type (U: unclear-type). To exclude extreme–color outliers and obvious photometric pathologies, we retained sources with $\rm 0.5 < u-r < 3.5$. The resulting working sample contains 73{,}945 galaxies: 41{,}701 star–forming, 12{,}792 composite, 10{,}312 Seyfert, and 7{,}140 LINER systems. In our analysis, star-forming galaxies are discarded by assuming that there is no AGN activity in them. 

We note that our emission-line selection criteria may introduce a bias toward galaxies with relatively strong and well-detected nuclear emission. The adopted continuum S/N and H$\alpha$/[OIII] peak-to-noise requirements can preferentially exclude heavily obscured AGNs and systems with very weak emission lines, including a fraction of the LINER population. Therefore, the final sample should not be regarded as fully representative of the entire local AGN host-galaxy population. Our results are most directly applicable to emission-line-selected AGNs with sufficiently strong optical line detections, and caution is required when generalizing the conclusions to heavily obscured or weak-line systems.

\section{Measurement and Analysis}\label{section:analysis}

The derivation of the physical quantities in this work is described
in detail in our previous studies \citep{Le+25a,Le+25b}. Here, we briefly
summarize the quantities and their derivation relevant to this analysis.

We obtained the stellar masses ($\rm \log M_{*}$), extinction-corrected UV-to-optical colors ($\rm u-r$), and SFRs by
cross-matching our sample with the SDSS photometric catalog, the MPA-JHU
catalog, and the GALEX-SDSS-WISE Legacy Catalog (GSWLC;
\citealp{Salim+16,Salim+18}). The [O\,III]
luminosities were corrected for internal extinction using the Balmer
decrement and the extinction law \citep{Cardelli+89}, adopting intrinsic
$\rm H\alpha/H\beta$ ratios of 2.86 and 3.1 for star-forming galaxies and AGNs,
respectively \citep{Osterbrock+06}. We further corrected the
star-formation contribution to [O\,III] emission based on the BPT diagram
following \citep{Kauffmann09}. 

To estimate the AGN bolometric luminosities, we applied a bolometric correction to the extinction-corrected [O\,III] luminosities following \citep{Kauffmann09}. For moderately powerful type-2 AGNs, they estimated bolometric correction factors of $\sim$500--800, while for lower-luminosity AGNs the correction may decrease to $\sim300$--600. We examined the [O\,III] luminosity distribution of our sample and found that the sources mainly span $\rm \log L_{\rm [OIII]}\sim38$--44, with $\sim70\%$ lying within $\rm \log L_{\rm [OIII]} = 40$--42. We therefore adopted the representative value of 600 used by \citep{Kauffmann09}, i.e., $\rm L_{\rm Bol} = 600\,L_{\rm [OIII]}$. We note, however, that a fixed bolometric correction introduces systematic uncertainty because the correction is not universal and may depend on various AGN properties, e.g., obscuration, luminosity, accretion state, spectral energy distribution, and narrow-line-region properties. Previous studies suggest source-to-source uncertainties of order $\sim0.3$--0.5 dex in [O\,III]-based bolometric estimates \citep[e.g.,][]{Heckman04,LaMassa09,Lamastra09,Pennell17}. Luminosity-dependent and source-to-source variations may introduce systematic offsets and additional scatter in the derived bolometric luminosities and Eddington ratios. For simplicity, we retain a fixed correction factor throughout this work, but the derived values should be interpreted with caution, particularly for low-luminosity sources such as LINERs, for which the correction factor may be lower than our adopted value \citep{Lamastra09}.

Black hole masses were estimated from the stellar mass--black hole mass relation \citep{Marconi03}, and the Eddington ratios were determined from the bolometric luminosities and black hole masses. We note that the stellar mass--black hole mass scaling relation has an intrinsic scatter of $\sim0.3$ dex, which propagates directly into the estimated black hole masses and represents an additional source of uncertainty in the Eddington ratios. The derived Eddington ratios should also be interpreted with caution because the use of a fixed [O\,III] bolometric correction may introduce luminosity-dependent systematic offsets and source-to-source scatter. These uncertainties primarily affect the absolute Eddington-ratio scale and may also influence the strength of the SFR--Eddington-ratio correlations to some degree. We further discuss these systematic uncertainties in Section~\ref{section:result}.

\begin{figure*}
\centering
	\includegraphics[width=0.90\textwidth]{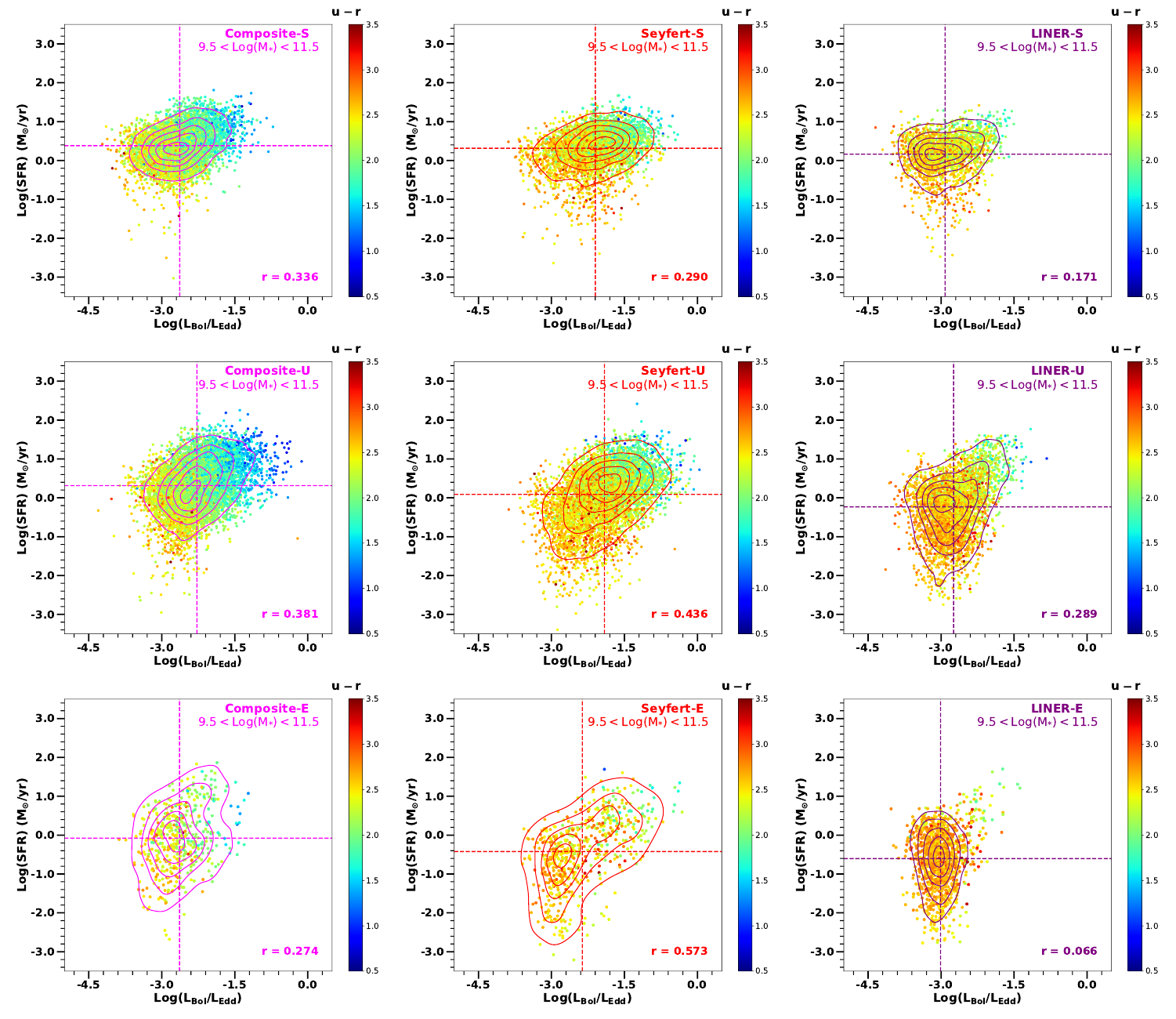}
			
	\caption{Distributions of SFR versus Eddington ratio for composite, Seyfert, and LINER galaxies, separated by host morphology. From top to bottom, the panels correspond to spiral (S), uncertain-type (U), and elliptical (E) systems, with stellar masses restricted to $\rm 9.5 < \log(M_{*}/M_{\odot}) < 11.5$. The $\rm \log(\mathrm{SFR})$--$\rm \log(L_{\rm Bol}/L_{\rm Edd})$ parameter space is binned into $150\times150$ cells, and the contours represent galaxy number-density levels, corresponding to 10\%, 30\%, 50\%, 70\%, and 90\% of the peak number density. The spectral class of each subsample is indicated within the corresponding panel. Dashed horizontal and vertical lines mark the median $\rm \log(\mathrm{SFR})$ and $\rm \log(L_{\rm Bol}/L_{\rm Edd})$, respectively, with different colors used for the three spectral classes. Point colors indicate $\rm u-r$. The Spearman rank-correlation coefficient, $\rm r_s$, is given in each panel.
	\label{fig:edd_contour}}
\end{figure*}

\section{Results and Discussions}\label{section:result}

Figure \ref{fig:edd_contour} presents the distributions of SFR as a function
of Eddington ratio for composite, Seyfert, and LINER galaxies, separated
into spiral, uncertain-type, and elliptical morphological types, color-coded according to $\rm u-r$ color. Positive
correlations between SFR and Eddington ratio are found in most spectral
and morphological subsamples. Galaxies
with higher SFRs and higher Eddington ratios are preferentially
associated with bluer colors, whereas systems with lower SFRs and lower
Eddington ratios tend to show redder colors. This may suggest that there is a common cold-gas supply that fuels both
star formation activity in the host galaxy and AGN activity in the central nucleus region, connecting young stellar populations, active star formation, and SMBH accretion.

We calculated Spearman correlation ($\rm r{_s}$) coefficients to display the correlations between SFR and Eddington ratio. 
The strength of the SFR--Eddington ratio relation, however, varies among
different spectral and morphological classes. For composite galaxies,
the correlation coefficients are $\rm r{_s} = 0.336$, $\rm r_{s} = 0.381$, and
$\rm r_{s} = 0.274$ for spiral, uncertain-type, and elliptical systems,
respectively. Seyfert galaxies show a different morphology dependence,
with the strongest correlation found in elliptical hosts
($\rm r_{s} = 0.573$), compared with uncertain-type ($\rm r_{s} = 0.436$) and spiral
($\rm r_{s} = 0.290$) systems. LINER galaxies generally show weaker
correlations, especially in elliptical hosts, where the relation is very
weak ($\rm r_{s} = 0.066$), compared with LINER-S ($\rm r_{s} = 0.171$) and
LINER-U ($\rm r_{s} = 0.289$). We note that the corresponding statistical significance tests show these correlations are significant ($\rm p<0.05$). 

The morphology-separated distributions further indicate that the
connection between star formation and SMBH accretion is not uniform
among different host-galaxy types. Spiral galaxies generally occupy
regions with higher SFRs and bluer colors in comparison to elliptical galaxies, which are
mainly found at lower SFRs and redder colors. Morphologically uncertain-type
galaxies show a much broader distribution in both SFR and Eddington
ratio, with some systems reaching SFRs comparable to or even higher than
those of spiral galaxies. This suggests that the uncertain-type is a heterogeneous population with diverse host properties. Interestingly, uncertain-type galaxies also exhibit relatively strong
SFR--Eddington ratio correlations, particularly for Seyfert systems.
This may indicate a closer connection between star formation and SMBH
accretion in at least part of this population, possibly related to
disturbed or interaction-driven gas inflows, although the uncertain-type
classification alone does not provide direct evidence for mergers or
interactions.

\begin{figure*}
\centering
    \includegraphics[width=0.90\textwidth]{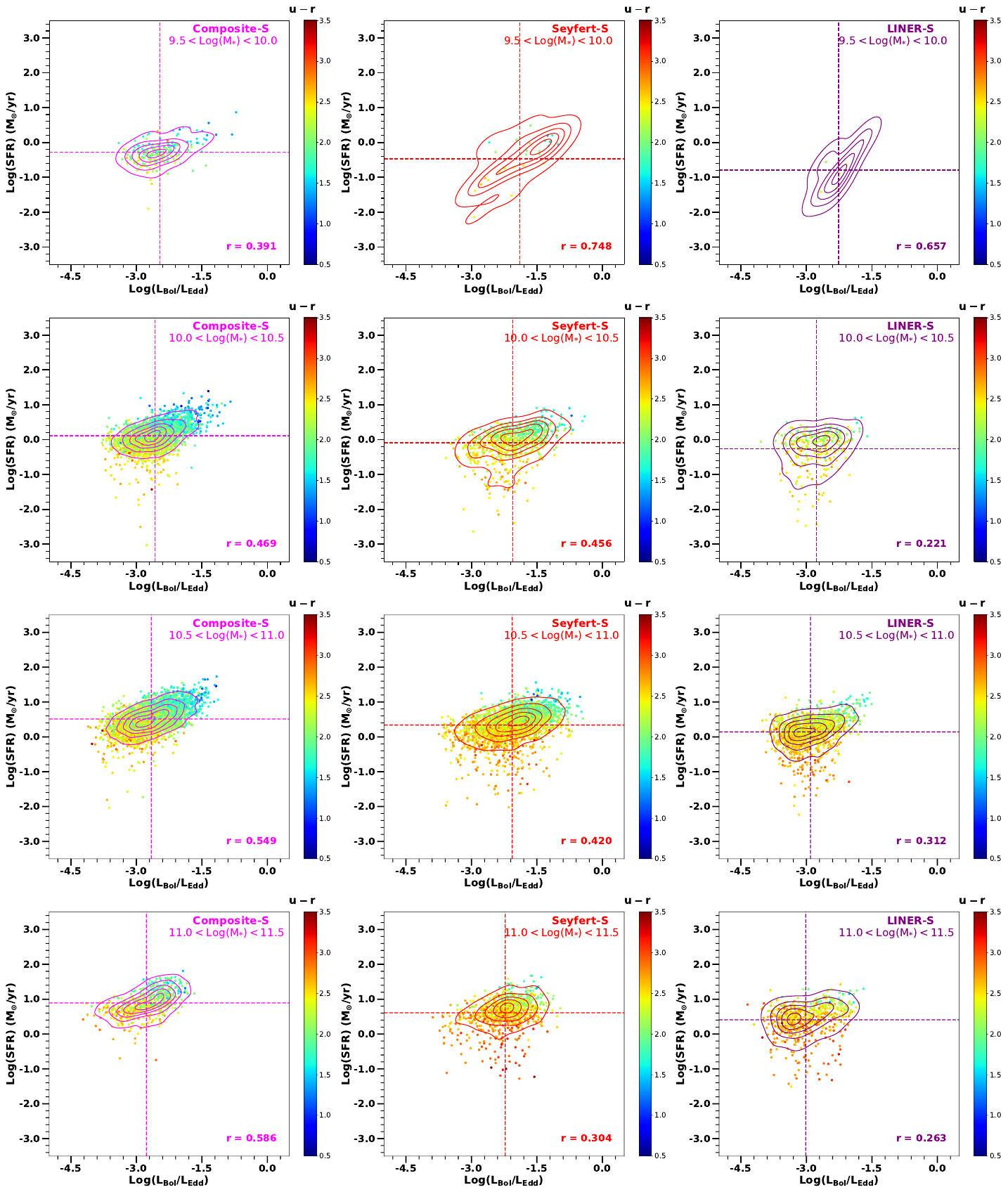}
    \caption{SFR--Eddington ratio distributions for spiral galaxies over
$\rm 9.5 < \log(M_{*}/M_{\odot}) < 11.5$, using stellar-mass bins of 0.5 dex.
Other plotting conventions are as in Figure~\ref{fig:edd_contour}.
    \label{fig:edd_contour_s}}
\end{figure*}

\begin{figure*}
\centering
   \includegraphics[width=0.90\textwidth]{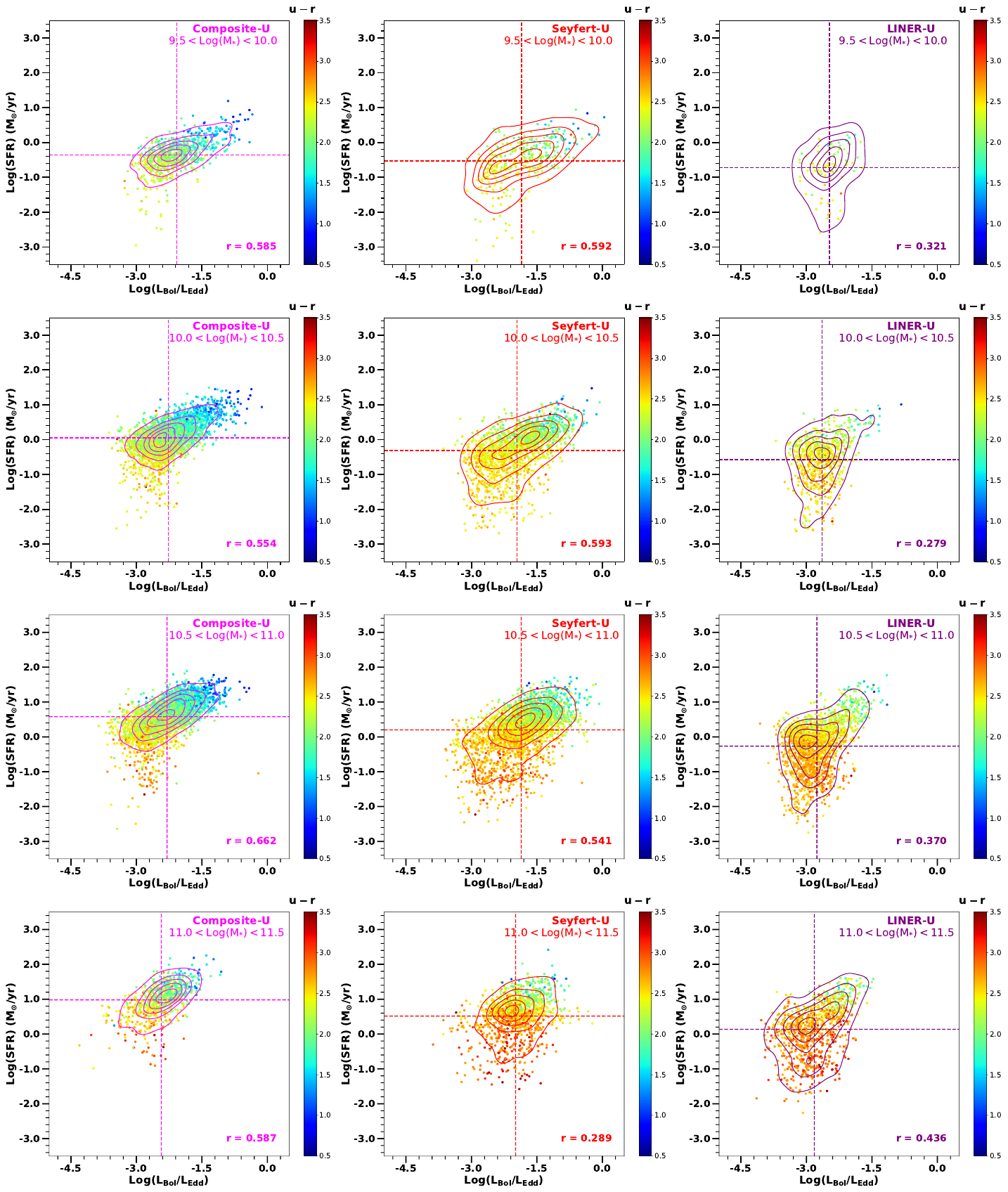}
    \caption{SFR--Eddington ratio distributions for uncertain-type galaxies over
$\rm 9.5 < \log(M_{*}/M_{\odot}) < 11.5$, using stellar-mass bins of 0.5 dex.
Other plotting conventions are as in Figure~\ref{fig:edd_contour}. 
    \label{fig:edd_contour_u}}
\end{figure*}

\begin{figure*}
\centering
    \includegraphics[width=0.90\textwidth]{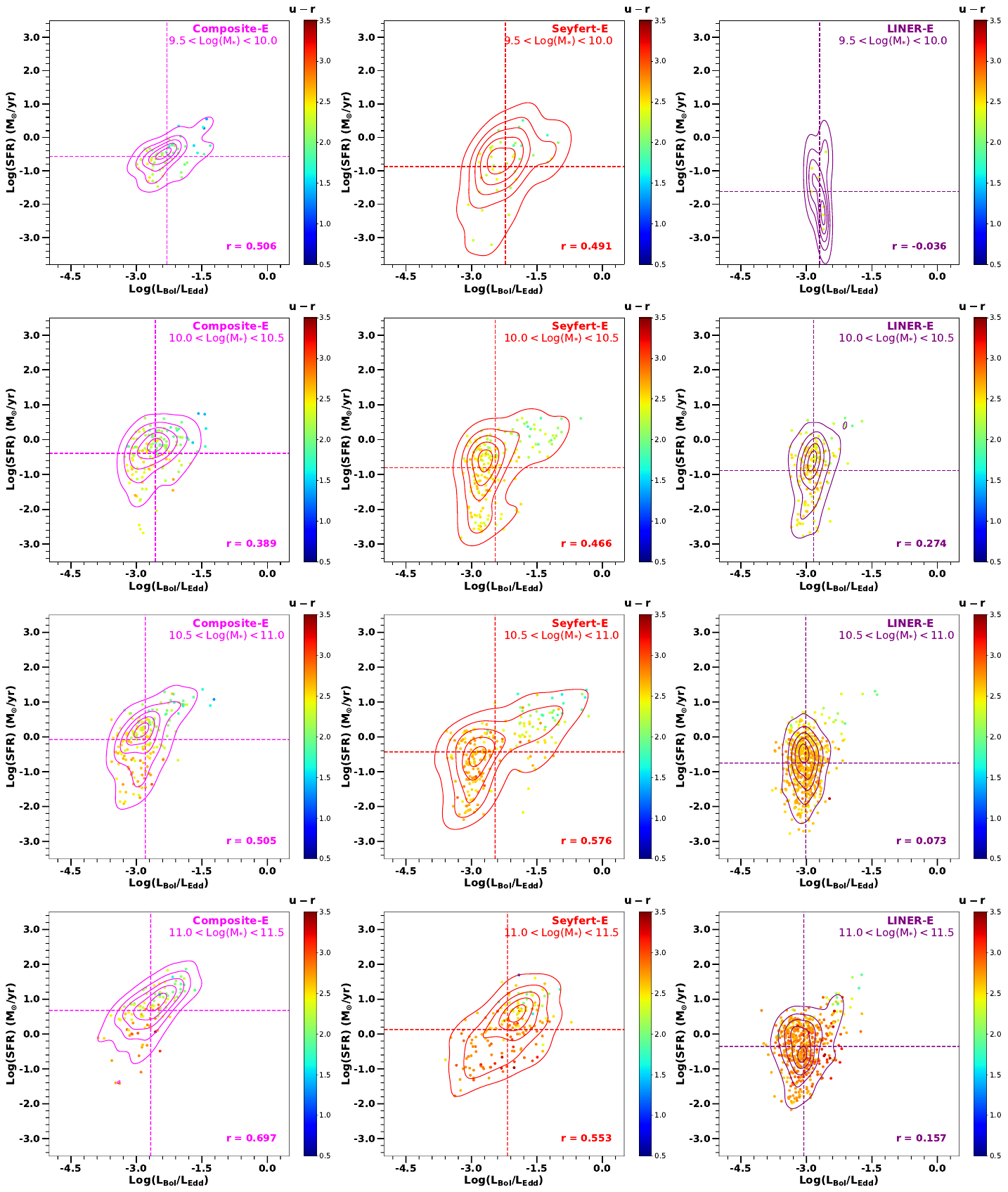}
    \caption{SFR--Eddington ratio distributions for elliptical galaxies over
$\rm 9.5 < \log(M_{*}/M_{\odot}) < 11.5$, using stellar-mass bins of 0.5 dex.
Other plotting conventions are as in Figure~\ref{fig:edd_contour}. 
    \label{fig:edd_contour_e}}
\end{figure*}

Figures \ref{fig:edd_contour_s}, \ref{fig:edd_contour_u}, and
\ref{fig:edd_contour_e} show the SFR--Eddington ratio relation after dividing
spiral, uncertain-type, and elliptical galaxies into four stellar-mass bins.
Positive correlations remain in most subsamples, indicating that the
global relation is not solely driven by stellar mass. Composite and
Seyfert galaxies generally retain moderate-to-strong positive
correlations across several mass bins, while LINER galaxies show weaker
correlations. This may suggest that composite and Seyfert systems are more strongly regulated by cold-gas availability, allowing star formation and SMBH accretion to respond to a common fuel supply. In contrast, low-level SMBH
activity in massive elliptical LINERs may be sustained by different
fueling channels, such as hot-gas accretion or stellar mass loss, thereby
weakening the direct connection between star formation and
radiative SMBH accretion. Note that the calculation of $\rm r_{s}$ in spiral galaxies for Seyfert-E and LINER-E ($\rm \log M_{*}/M_{\odot}$ =  9.5$-$10.0) should be considered with caution because the number of data points is small. As noted in Section~\ref{section:sample}, we adopted a fixed bolometric correction factor to estimate the bolometric luminosities and Eddington ratios. Source-to-source and luminosity-dependent variations in this correction may therefore affect the derived $r_s$ coefficients, particularly for low-luminosity sources. However, adopting a different uniform correction factor would shift all sources by the same amount along the Eddington-ratio axis and would not change their rank ordering or the resulting $\rm r_{s}$ coefficients.

Additionally, we find that the median Eddington ratio of Seyfert galaxies is higher than that of composite and LINER galaxies, indicating a higher typical SMBH accretion level in Seyferts. The result may indicate the important impacts of gas supply and AGN feedback in the evolutionary pathways of different galaxy populations \citep{Le+25a}. Among the morphological classes, uncertain-type galaxies exhibit a higher median Eddington ratio than both spiral and elliptical galaxies. This may indicate that at least part of the morphologically uncertain-type population hosts enhanced nuclear activity, possibly associated with disturbed structures, galaxy interactions, or mergers that can drive gas toward the central regions. However, we should note that the Galaxy Zoo uncertain classification is not uniquely associated with mergers and may also arise from limited image quality, high disk inclination, or complex internal morphology. Therefore, our current data cannot distinguish whether the enhanced nuclear activity in the U-class is primarily driven by merger-induced gas inflow or by other non-interaction-related processes.

Overall, our results show that the SFR--Eddington ratio relation depends
jointly on spectral class, host morphology, and stellar mass. The persistence of positive correlations within each stellar-mass bin supports a
physical link between star formation and SMBH accretion, while the weak
relation in elliptical LINERs may indicate limited cold-gas availability and/or a different SMBH fueling regime in massive, quiescent galaxies.

In addition, the correlation between SFR and Eddington ratio alone may not fully capture the underlying physical connection between star formation and AGN activity. We therefore also consider the specific SFR (sSFR), defined as the SFR normalized by stellar mass, which provides a more appropriate measure for comparing galaxies with different stellar masses. Comparing sSFRs is more informative and physically meaningful than comparing SFRs alone,  because sSFR normalizes the star formation activity by stellar mass, allowing a fairer comparison among galaxies with similar physical properties \citep{Xue+10}. We will further examine the relation between sSFR and Eddington ratio in future work to better characterize the connection between host-galaxy star formation and nuclear SMBH accretion \citep{Le+26}.

\section{Summary}\label{section:sum}

Using a local sample ($\rm z < 0.3$) of galaxies with high-S/N
optical emission-line measurements, we investigate the connection between
star formation and SMBH accretion across composite, Seyfert, and LINER
galaxies. We further separate the galaxies into spiral, uncertain-type, and
elliptical morphological classes and examine the SFR--Eddington ratio
relation over different stellar-mass ranges. The $\rm u - r$ color is used to trace differences in stellar populations. 
Our results are briefly listed as follows:

\smallskip
(1) SFR is positively correlated with Eddington ratio in most spectral
and morphological subsamples, indicating that galaxies with stronger
star formation generally host more actively accreting SMBHs. Systems with
high SFRs and high Eddington ratios are preferentially associated with
bluer colors, whereas low-SFR, low-Eddington-ratio systems tend to have
redder stellar populations.

\smallskip
(2) The strength of the SFR--Eddington ratio relation depends on
both spectral class and host morphology. For the full stellar-mass range,
composite-U galaxies show a stronger correlation than composite-S and
composite-E systems, while Seyfert-E galaxies exhibit the strongest
correlation among the Seyfert morphological class. In contrast,
LINER-E galaxies show an exceptionally weak relation ($\rm r_{s} = 0.066$),
compared with LINER-S ($\rm r_{s} = 0.171$) and LINER-U ($\rm r_{s} = 0.289$).

\smallskip
(3) After dividing the galaxies into different stellar-mass bins, positive
SFR--Eddington ratio correlations remain in most subsamples, demonstrating
that the observed connection is not solely driven by stellar mass.
Composite galaxies generally retain moderate-to-strong correlations,
while Seyfert galaxies also show clear positive trends across most
morphological and mass bins.

\smallskip
(4) LINER galaxies show the strongest morphological dependence. LINER-S and
LINER-U galaxies retain weak-to-moderate positive correlations in several
stellar-mass bins, whereas LINER-E galaxies exhibit consistently weak
correlations. This suggests that the connection between star
formation and radiative SMBH accretion becomes substantially weaker in
massive elliptical LINER hosts.

\smallskip
Overall, our results indicate that the coupling between star formation
and SMBH accretion depends not only on stellar mass and spectral class,
but also on host-galaxy morphology. The persistence of the
positive SFR-Eddington ratio relation within various stellar-mass bins supports a common gas supply
as a possible link between star formation and radiative SMBH accretion,
while the weak relation in elliptical LINERs may be due to a reduction of gas
fueling in these systems. 

\section*{Acknowledgments}
We thank the reviewer for providing valuable suggestions and comments that significantly improved this paper. 
H.A.N.L. acknowledges the support from the Fundamental Research Funds for the Central Universities (WK2030000057). This work has been supported by the National Natural Science Foundation of China (12473014 and 12025303) and the Research Start-up Funding of USTC (KY2030000256). 
 
\section*{Conflict of Interest}

The authors declare that they have no conflict of interest.

\section*{Biographies}

Huynh Anh N. Le received her Ph.D. in Astronomy from Kyunghee University in South Korea in 2016. She is an associate researcher at the School of Physics, University of Science and Technology of China. Her research mainly focuses on active galactic nuclei.

Yongquan Xue received his Ph.D. in Astronomy from Purdue University in the United States in 2008. He is a professor at the School of Physics, University of Science and Technology of China. His research mainly focuses on active galactic nuclei.

Xiaozhi Lin received his Ph.D. in Astronomy from the University of Science and Technology of China in 2021. He is a special-term associate professor at the School of Electronic Engineering and Intelligent Manufacturing, Anhui Xinhua University. His research mainly focuses on active galactic nuclei.

%
%





%
%



\end{document}